\documentclass[10pt,sigconf,letterpaper,nonacm]{acmart}
\usepackage{booktabs}
\usepackage{xspace}
\usepackage{tabularx}
\usepackage{xcolor} 
\usepackage{natbib}
\newcommand{\myparagraph}[1]{\vspace{5pt}\textbf{#1}\hspace{5pt}}
\newcommand{\mypara}[1]{\vspace{5pt}\textbf{#1}\hspace{5pt}}
\newcommand{\keyinsight}[1]{%
  \medskip\noindent
  \hangindent=1.2em\hangafter=1%
  {$\blacktriangleright$}\hspace{0.4em}{\textit{\textbf{Takeaway:}}} \textit{#1}%
  \smallskip
}

\title{A first look at the Reach and Effects of the FCC’s Proposed Interconnection Ban}

\newcommand{\cuhk}{\makebox[0pt]{The Chinese University of Hong Kong}}
\makeatletter
\newcommand{\jointfirstauthormark}{\if@ACM@anonymous\else\authornotemark[1]\fi}
\makeatother

\author{Richa Priyanka}
\authornote{Both authors contributed equally to this work.}
\affiliation{%
  \institution{University of Michigan}
  \city{Ann Arbor}
  \country{USA}}

\author{Wentao Du}
\jointfirstauthormark
\affiliation{%
  \institution{\cuhk}
  \city{Hong Kong}
  \country{China}}

\author{Weitong Li}
\affiliation{%
  \institution{KAIST}
  \city{Daejeon}
  \country{South Korea}}

\author{Roya Ensafi}
\affiliation{%
  \institution{University of Michigan}
  \city{Ann Arbor}
  \country{USA}}

\author{Diwen Xue}
\affiliation{%
  \institution{\cuhk}
  \city{Hong Kong}
  \country{China}}

\begin{document}

\begin{abstract}
In May 2026, the FCC proposed restricting US carriers from interconnecting with Covered List carriers and their affiliates. In response, network operators and industry groups warned of scope and routing impact, raising questions such as: Who is covered? How much routing is affected? What happens to latency, path length and visibility?

We present the first systematic study of these questions, combining corporate ownership records, BGP observations, traceroutes, and a live network-exclusion experiment using RPKI. We show the named carriers have little presence in observed routing, but their parents' and affiliates' interconnections with US carriers appear in 7.99\% of BGP observations, comparable to those of global transit providers. These interconnections are concentrated among a handful of networks and extend well beyond US--China routes. When we exclude PCCW (the most prevalent covered affiliate), paths largely shift to other major transit providers, with modest increases in path length and latency. However, one-third of dependent paths slow by more than 5~ms, including 1.7\% by at least 50~ms.

Our results suggest an interconnection ban such as the proposed one would have cascading effects on global routing, well beyond the FCC's intended scope. Thus, any interconnection ban must define its scope precisely. Otherwise, carriers unable to identify covered networks may over-comply, disconnecting from far more networks than the rule requires.

\end{abstract}

\maketitle

\section{Introduction}
The Internet's global reach emerged from voluntary cooperation among tens of thousands of independently operated networks, and for most of its history it has been governed through that cooperation rather than through regulation. Increasingly, however, governments are regulating Internet infrastructure, citing national security and foreign policy concerns~\cite{fcc2021chinaTelecom, eu2022rt, epifanova2020sovereign}. Yet the information needed to understand the consequences of these policies is often fragmented; the networks involved are complex and analyzing them requires specialized expertise and tools. As a result, many such policies are debated, some adopted, and put into effect before anyone can measure their consequences, and their collateral effects become visible only afterward. 

The US Federal Communications Commission (FCC) is now considering such a restriction. In May 2026, it issued a Notice of Proposed Rulemaking (NPRM) asking whether US carriers should be prohibited from interconnecting with the carriers on its Covered List~\cite{fccCoveredList2026} and their affiliates~\cite{fcc2026nprm}. Specifically, the NPRM seeks data on the potential consequences of the proposed regulation. Unlike conventional depeering between individual networks, this would be mandatory and potentially span many interconnection relationships. The proposal's open-ended scope led many network operators and industry groups to file comments. Nearly all of them warned that a broad ban would be costly, difficult to comply with, and potentially harmful to routing~\cite{chinatelecom2026,beers2026,chen2026,cccme2026,chinaunicom2026,ustelecom,tia2026,iti2026,von2026,ncta,nydps2026,ntca,incompas2026,ctia2026comments,dmit2026,fdd,msf2026,scarborough2026,feith2026}. However, most comments failed to include sufficient supporting evidence, so these concerns remain largely unquantified.

Because this regulation has not yet been adopted, it presents a rare and urgent opportunity to evaluate the network-level consequences of a policy before, rather than after, it takes effect. To provide empirical evidence to inform the rulemaking, we investigate five questions drawn from the NPRM and the comment records: 
(Q1)~Which networks are covered?
(Q2)~How much routing is affected?
(Q3)~Can US carriers comply with a broad ban?
(Q4)~How much slower are rerouted paths? and
(Q5)~How do path length \& visibility change?

Answering these questions is challenging because it requires translating a rule written in legal language into measurable network properties. For instance, identifying covered networks~(Q1) necessitates tracing corporate ownership to determine which entities fall under the proposed restriction, then linking associated ASNs---information not readily available in registry records; characterizing affected interconnections~(Q2--Q3) requires measurements to identify where these networks appear in routing and isolating links that a ban would potentially break; and assessing changes in routing~(Q4--Q5) requires measuring how paths change when a covered network is excluded.

In this paper, we present the first systematic study of the reach and effects of the FCC's NPRM. First, to identify covered networks, we trace ownership through FCC orders, corporate filings, and company registers, and map the resulting entities to ASNs using RIR records, CAIDA AS2Org, and ASINT~\cite{caidaAs2Org,xu2025asint}. Next, to characterize their interconnections, we analyze BGP observations from RouteViews and RIPE RIS and leverage RIPE Atlas probes to conduct traceroute measurements~\cite{routeviews,ripeRIS,ripeAtlas}. Finally, to assess routing consequences, we perform selective RPKI invalidation~\cite{li2026rscope} using the PEERING testbed to exclude the most prevalent covered affiliate from paths to an experimental prefix~\cite{schlinker2019peering}.

Together, our ownership analysis, BGP observations, traceroutes, and routing experiment show:

\mypara{The set of covered networks depends heavily on which scope the FCC adopts and is difficult to identify.} The 6 Covered List carriers we study (Section~\ref{sec:background-covered}) hold only 3 ASNs, but their affiliates add 110 more, and the NPRM's broadest clause could extend to 14,471 ASNs registered in countries designated as foreign-adversaries~\cite{fcc2026nprm}. Thus, how far the FCC extends the rule changes the number of covered networks by four orders of magnitude. More, registry data alone cannot identify these networks. A search of registry records for the carriers' names finds none of the 110 affiliate ASNs (Section \ref{sec:result1}).

\mypara{The affected interconnections are widespread in routing but concentrated in a few networks.} Adjacencies between covered networks (including affiliates) and US carriers appear in 7.99\% of BGP observations and involve 421 distinct AS pairs. These adjacencies, however, are concentrated among a handful of carriers, with PCCW (AS3491) alone accounting for 27.9\% of adjacency observations. They also extend well beyond US--China routes, appearing on paths between third-party countries that touch neither the US nor China (Section \ref{sec:result2}).

\mypara{A broad ban presents significant compliance challenges.} Among these BGP adjacency observations, most involve peering links (58.3\%) or links where US carriers sell transit to covered networks (40.3\%), so replacing these relationships could raise costs for US carriers. Also, in our traceroute measurements, we observed that more interconnections between US carriers and covered networks lie entirely abroad (54.3\%) than within the US (15.2\%). Finally, 0.30\% of all BGP observations involve a US carrier connecting to a covered network indirectly through other networks, whose routing cannot be fully observed or controlled (Section \ref{sec:result3}).

\mypara{Rerouting has small median latency effects but exposes traffic to new networks and foreign hubs.} After experimental route exclusion of PCCW---the most prevalent covered network---median RTT increases by 1.0~ms. 34.7\% of paths dependent on PCCW slow by more than 5~ms, including 1.7\% that slow by at least 50~ms. Moreover, 93.4\% of these paths are routed through new ASes, while adding a median of one router hop. Roughly 1 in 3 observed interconnections shifts from the destination's country to a foreign hub and thus falls under another country's jurisdiction (Section \ref{sec:result4}, \ref{sec:result5}).

These findings show that the proposed regulation could affect routing well beyond the Covered List networks and US--China traffic. The consequences depend heavily on how covered networks and prohibited interconnections are defined. The NPRM's ambiguous definitions can lead to over-compliance, causing carriers to disconnect from far more networks than the FCC intends to restrict. 

Finally, we hope this work adds empirical evidence to the NPRM and demonstrates the role of independent Internet measurement in evaluating proposed regulations before they take effect. We urge caution and precision in defining the scope of any interconnection ban. As governments increasingly intervene in how networks interconnect, we hope this work motivates further development of the measurement tools and datasets needed to support evidence-based Internet governance.
\section{Background}
In May 2026, the FCC released NPRM FCC 26-29 in WC Docket 26-82, proposing to exclude carriers on its Covered List from domestic Section 214 authority and asking whether US carriers should be barred from interconnecting with them~\cite{fcc2026nprm}. This section describes the Covered List, Section 214 authority, the NPRM, and the comment record, which together motivate our measurements.

\subsection{Covered List \& Section 214 Authority}
\label{sec:background-covered}
The Secure and Trusted Communications Networks Act of 2019 directs the FCC to publish a Covered List of equipment and services that national-security agencies have determined pose an unacceptable risk~\cite{congressstc2020}. 
When the NPRM was issued, the Covered List named five telecommunications carriers: China Telecom (Americas), China Mobile International USA, China Unicom (Americas), Pacific Networks, and ComNet~\cite{fccCoveredList2026}.\footnote{Update (December 2026): On December 2, 2026, the FCC added to the Covered List certain communications services of RETN US LLC, including IP transit, peering, remote Internet exchange access, and BGP routing services, and similarly extended the listing to the services of RETN US LLC's affiliates, subsidiaries, and parent companies~\cite{fcc2026retn}.}

Under Section 214 of the Communications Act, a carrier needs FCC authority to provide interstate or international telecommunications service in the US. Since 1999, FCC has granted domestic authority by a blanket order to carriers, but they each have to apply to get approval for international authority~\cite{blanketorder214}. In 2019, the FCC denied China Mobile's application for international Section 214 authority. It subsequently revoked the domestic and international Section 214 authorizations of China Telecom Americas in 2021 and China Unicom Americas, Pacific Networks, and ComNet in 2022~\cite{fcc2019chinaMobile,fcc2021chinaTelecom,fcc2022cu,fcc2022pnc}. These actions ended the carriers' ability to sell telecommunications service in the US. However, these carriers continue to operate US points of presence, peer with US networks, and sell IP transit, and they remain visible in routing today.

\subsection{FCC's NPRM on Interconnection}
\label{sec:background-nprm}
The NPRM \emph{proposes} excluding Covered List entities and their current and future affiliates and subsidiaries, from blanket domestic Section 214 authority. An affiliate is an entity ``that (directly or indirectly) owns or controls, is owned or controlled by, or is under common ownership or control with another'', with a 10\% equity threshold~\cite{fcc2026nprm}. 

The NPRM \emph{tentatively concludes} that continued interconnection between US carriers and these entities presents a national-security risk, reasoning that they can access or manipulate data, including by misrouting traffic. It then \emph{asks} whether to prohibit carriers from interconnecting with excluded entities ``directly or indirectly, and with any facilities they own or operate, including PoPs and data centers''; and whether to extend the exclusion to ``any entity owned by, controlled by, or subject to the jurisdiction of a foreign adversary'', which currently names China (including Hong Kong and Macau), Cuba, Iran, North Korea, Russia, and the Maduro regime. It also asks how many providers interconnect with Covered List carriers today, what breaking those links would cost, and what data sources could answer these questions. 

How far the prohibition would reach depends on what counts as \textit{interconnection} and which networks are \textit{covered}, both of which the NPRM leaves open.
A central ambiguity is therefore whether a prohibition would cover IP peering and transit.
It is also unclear whether a prohibition would reach only direct US--covered adjacencies or also indirect connections through other networks, so we measure not only the case where only direct adjacencies are broken but also the case where covered networks are removed from US paths entirely.
Another ambiguity relates to the definition of covered networks. The NPRM introduced three progressively broad sets: the named carriers on the Covered List (S1), named carriers and their affiliates (S2), and all networks registered in foreign-adversary jurisdictions (S3). 
The NPRM also considers other measures, including a ban on transactions with Covered List entities and restrictions on entities that install covered equipment. We limit our study to its proposed prohibition on \textit{interconnections} and its routing implications.

\subsection{Operators \& Industry Group Comments}
Several parties filed comments in response to the proposal. These included eight trade associations spanning wireless, cable, rural, competitive, cloud, equipment, and VoIP providers; the two covered carriers still operating in the US; a Chinese trade body; a cloud hosting provider; three think tanks; a state regulator; and two individuals. Nearly all support the narrowest clause in the proposed rule and oppose a broad or indirect interconnection ban, urging the Commission to name the entities and to limit any ban to direct, contractual, domestic Title II interconnection with a safe harbor for indirect traffic~\cite{chinatelecom2026,beers2026,chen2026,cccme2026,chinaunicom2026,ustelecom,tia2026,iti2026,von2026,ncta,nydps2026,ntca,incompas2026,ctia2026comments,dmit2026,fdd,msf2026,scarborough2026,feith2026}. The comments also laid out their predictions and estimates---without any evidence for how the estimates were calculated---on what interconnection ban would do to routing. We group these predictions into five key questions.

\myparagraph{Which networks are covered?}
Several comments argue that they have no practical way to determine which networks the exclusion reaches~\cite{ncta,ntca,tia2026,incompas2026,dmit2026}. Covered List determinations rest on intelligence and inter-agency assessments unavailable to private parties~\cite{ntca}, and whether an entity is an affiliate or subject to foreign jurisdiction depends on ownership, governance, and contractual facts that third parties cannot readily discover~\cite{ntca,ncta}. The rural broadband association (NTCA) in particular said they cannot identify the ownership structure of the networks they interconnect with~\cite{ntca}. They therefore ask the Commission to publish the specific entities to which any restriction applies~\cite{ncta,tia2026,ntca}, and, if it adopts the affiliate or foreign-adversary readings, to define the criteria precisely enough that compliance is possible without sweeping in companies with minority foreign investment, foreign supply chains, or non-controlling commercial ties~\cite{incompas2026,dmit2026}.

To assess which networks would be covered and how readily carriers could identify them, we construct ASN sets under each definition in the NPRM using corporate ownership and registry records, then evaluate the reliability of registry data alone (Section \ref{sec:result1}).

\myparagraph{How much routing is affected?} The NPRM asks how many providers would be affected, whether other carriers currently interconnect with Covered List carriers, and what costs those carriers would incur. The covered carriers, in their comments, describe their footprint as large. CTA---China Telecom (Americas)---states that it ``is peered with more than 30 Tier 1 and Tier 2 U.S. ISPs'' and carries a significant portion of the Internet traffic flowing in and out of China~\cite{chinatelecom2026}. CUA---China Unicom (Americas)---states that it maintains interconnection agreements with US carriers and that Chinese-funded operators ``collectively serve as the primary gateways for US-China traffic, so that US providers with CUA agreements'' would no longer be able to reach China directly~\cite{chinaunicom2026}. Industry filers describe the compliance burden in the same terms: NTCA expects the proposal to eliminate significant PoPs from US networks, with the burden falling hardest on small and rural providers that lack resources to vet interconnection points~\cite{ntca}; Voice on the Net Coalition (VON) expects every US communications company to sever or reconfigure connections across IP transit, peering, and colocation~\cite{von2026}. CTA and China Chamber of Commerce for Import and Export of Machinery and Electronic Products (CCCME) add that the harm would fall on US businesses that are not themselves the subject of any security concern~\cite{chinatelecom2026,cccme2026}. 

To assess the extent of the impact, we measure how frequently US carriers interconnect with covered networks \textit{today} based on their adjacencies in BGP and traceroutes, and identify the networks and regional paths on which they appear (Section \ref{sec:result2}).

\textbf{Can US carriers comply with a broad ban?}
The NPRM asks whether to prohibit interconnection ``directly or indirectly'' and whether to extend the prohibition to facilities such as PoPs and data centers. The comments argue that an indirect interconnection ban would be hard to comply with because a network cannot see or control where its traffic goes beyond its immediate peers. VON explains that BGP selects paths hop by hop and does not let an originating network dictate or even fully observe the path beyond its immediate peers, so a US carrier may have no visibility into whether its transit provider interconnects with a covered entity several hops downstream~\cite{von2026,ntca}; CTA says every carrier would have to investigate every path a communication might conceivably take~\cite{chinatelecom2026}; the wireless trade association (CTIA) concludes that even severing physical links would not achieve a ban on indirect interconnection~\cite{ctia2026comments}. The competitive communications and AI infrastructure association (Incompas) and the information technology industry council (ITI) accordingly ask that any prohibition be limited to direct, contractual Title II relationships with a knowledge standard and a safe harbor for indirect and multi-hop traffic~\cite{incompas2026,iti2026}. They also dispute that the location of an interconnection determines risk. A cloud infrastructure provider (DMIT) argues that BGP risks do not depend on where a link is, and that prohibiting a US interconnection point leaves the same routes and reachability relationships to appear elsewhere such as London, Frankfurt, Tokyo, Singapore, or Hong Kong~\cite{dmit2026}. The broadband association (USTelecom) and ITI argue in the opposite direction that a direct, monitored handoff gives US providers more visibility and control than the same traffic transiting several foreign networks~\cite{ustelecom,iti2026}, while the foundation for defense of democracies (FDD) asks that covered entities be prevented from gaining indirect access through domestic carriers~\cite{fdd}. 

To examine the feasibility of compliance, we characterize the commercial relationships and geographic locations of observed interconnections, and measure how often covered networks appear on paths without a direct US-carrier adjacency (Section \ref{sec:result3}).

\myparagraph{How much slower are rerouted paths?}
 Most comments claim that traffic forced off direct paths would be slower.
 Chen, an independent network engineer, commented that the regulation would function as a placebo of security while imposing real, ongoing penalties on performance~\cite{chen2026}.
 CTA predicts increased latency, reduced throughput, higher bandwidth costs, and degraded service quality as traffic is forced through third-party transit or more distant regional nodes~\cite{chinatelecom2026}; CUA predicts fewer, more congested pathways with higher latency and packet loss, and notes that latency-sensitive uses such as financial trading currently depend on the direct China--US cable~\cite{chinaunicom2026}. INCOMPAS and ITI predict measurable latency increases from rerouting through non-US hubs~\cite{incompas2026,iti2026}, and DMIT estimates that bypassing optimized trans-Pacific paths could raise effective delivery costs for China-bound workloads by 15--20 times in some cases~\cite{dmit2026}.

To assess the performance consequences of excluding a covered network, we use selective RPKI invalidation to exclude PCCW, the most prevalent covered affiliate, from paths to an experimental prefix (Section~\ref{sec:result4}).

\myparagraph{How do path length \& visibility change?}
The comments predict three effects on the shape of routing. First, \textit{longer paths}: ITI contrasts ``a single, direct, well-monitored handoff between two peered networks at a U.S. exchange'' with the same traffic transiting through additional networks across multiple jurisdictions~\cite{iti2026}. Second, \textit{relocation}: ITI and INCOMPAS predict that interconnection would move to hubs in Europe and Asia-Pacific, naming London, Frankfurt, Singapore, and Tokyo, reducing US visibility into global traffic flows~\cite{iti2026,incompas2026}; Other comments predict rerouting through transit providers in Canada, Mexico, or Europe~\cite{chen2026}; USTelecom and the Internet and TV association (NCTA) predict traffic pushed through foreign or less accountable intermediaries, weakening visibility and incident response~\cite{ustelecom,ncta}. Third, \textit{reduced resilience}: VON predicts reduced path diversity and single points of failure~\cite{von2026}; CTIA predicts reduced redundancy and greater vulnerability during cable cuts~\cite{ctia2026comments}; CUA argues that consolidating interconnection into fewer carriers would increase rather than decrease vulnerability~\cite{chinaunicom2026}.

To examine how routing adapts when a covered network is excluded, we compare path lengths, identify replacement networks, and measure handoff location changes (Section~\ref{sec:result5}).

\section{Methodology}
To investigate the routing implications of the FCC's proposed interconnection restrictions, we first identify the potentially affected networks, then measure their interconnections and routing paths using BGP and traceroutes, and finally conduct experiments comparing paths with and without a covered network to assess changes in routing and performance.

\subsection{Phase 1: Mapping Legal Entities to ASNs}
\label{sec:method-phase1}
The FCC's proposed restrictions target legal entities, while Internet routing operates at the AS level. We therefore map the potentially covered entities under the restrictions and US carriers affected to their corresponding ASNs, as defined in Table~\ref{tab:networksets}. We perform this mapping conservatively, adding an ASN to a set only when the available evidence supports its membership. 

\begin{table}[!t]
\centering

\begingroup
\small
\setlength{\tabcolsep}{4pt}
\renewcommand{\arraystretch}{1}

\begin{tabularx}{\columnwidth}{
  @{}
  l
  l
  >{\raggedright\arraybackslash}X
  @{}
}
\toprule
\textbf{Category} &
\textbf{Set} &
\textbf{Networks Included} \\
\midrule
Covered & S1 & The Covered List carriers \\
        & S2 & S1 plus affiliates with documented
               ownership or control relationships \\
        & S3 & Networks registered in foreign-adversary
               jurisdictions (NPRM question) \\
\midrule
US & US-registered & All US-registered networks \\
   & US carriers   & US-registered networks providing
                     transit or access services \\
\bottomrule
\end{tabularx}
\endgroup
\caption{Network Sets Defined by the FCC's Proposal.}
\label{tab:networksets}
\end{table}

\myparagraph{Covered networks.} 
We construct three ASN sets reflecting different scopes of covered entities the NPRM proposes (Section~\ref{sec:background-nprm}): the named Covered List carriers (S1), their affiliates (S2), and networks registered in foreign-adversary jurisdictions (S3).
We identify ASNs directly registered to the named carriers using CAIDA's as2org dataset~\cite{caidaAs2Org}. 

The proposed exclusion also includes the S1 carriers' affiliates, which may register ASNs under different company names across multiple Regional Internet Registries (RIRs). This can make them difficult to identify using standard tools like CAIDA's as2org, which records ASN registrants rather than corporate ownership. For example, ChinaNet alone appears under 106 distinct WHOIS organization handles~\cite{xu2025asint}. To identify candidate affiliates, we use ASINT, which combines WHOIS, as2org, PeeringDB~\cite{peeringdb}, and publicly available information from company websites, Wikipedia, and news sources. ASINT uses an LLM to classify organizational relationships as aliases, parent–child, or unrelated, grouping 111,470 ASNs into 81,233 organization families. These families provide a broader candidate set than registry records alone. However, ASINT does not establish whether these relationships satisfy the NPRM's ownership or control criteria, requiring independent verification.

We therefore included a candidate affiliate only if we could \textit{manually} trace its registrant's ownership to the parent group of a named carrier, using FCC orders, corporate filings, and company registries. Starting from each named carrier, we identified its parent companies and their ownership interests in related entities, applying the NPRM's 10\% ownership or control threshold (Section~\ref{sec:background-nprm}). For indirect ownership, we multiplied ownership shares along each chain, except that a company's holdings count in full toward an owner that controls it (through a majority stake or otherwise), following the FCC's attribution rule (47 CFR~\S63.09, Note~2).\footnote{Update (December 2026): On December 4, 2026, the FCC ordered Reach Ltd., a joint venture of PCCW and Telstra, to show cause why the FCC should not revoke Reach's Section 214 authority~\cite{fcc2026reach}. Counting each link of 50\% or more in full (47 CFR~\S63.18(h)(1)(ii)), as we do, the order attributes to China Unicom an 18.39\% voting interest in Reach through PCCW and its subsidiary HKT, and states that Reach's international telecommunications services are on the Covered List as those of an affiliate of China Unicom (Americas). Nevertheless, no ASN is registered to Reach or its subsidiaries.}

We then mapped these entities to ASN registrants in CAIDA's as2org dataset using legal names, former names, registry spellings, and matching registration countries. This process yielded 125 candidate ASNs. We checked each candidate's current RIR registration record against the ownership filings and excluded customer networks registered by a group company or ASNs whose registrant belonged to a different company. For example, we excluded AS9665, which listed the Hong Kong Post Office under a CITIC Telecom CPC registrant, and AS17560, whose records mixed Pacific Internet and Telstra information.

The broadest reading, under Section 1.70001(g)(3), covers entities by their principal place of business, headquarters, incorporation, or organization under the laws of a foreign adversary or a country controlled by one. The registration-country set S3 contains every ASN whose AS Rank country is China (inc. HK \& MO), Cuba, Iran, North Korea, or Russia~\cite{asrank}.

\myparagraph{US carriers}
To identify US carriers subject to the proposed restriction, we consider both a network's US registration \textit{and} whether it provides connectivity services. We selected ASNs that are 1) registered in the US according to AS Rank; and 2) classified as NSP or Cable/DSL/ISP in PeeringDB (Sep'26 snapshot). This yielded 1,787 US carrier ASNs. For each covered network set, we exclude any overlapping ASNs from the US carrier set before measuring interconnections.

\subsection{Phase 2: Control-Plane Routing}
\label{sec:method-phase2}
BGP data provides a control-plane view of Internet connectivity through the routes networks advertise to reach destination prefixes. Each advertised route carries the sequence of ASes a packet would traverse, so BGP data lets us see which networks sit on the paths to each part of the Internet, as observed from the networks that release their routing tables. 
We collect control plane data from BGP collectors, which archive the destination prefixes and AS paths that participating networks advertise to them. RouteViews and RIPE-RIS~\cite{routeviews,ripeRIS} publish these as periodic routing-table snapshots, providing views of routing from participating networks across different geographic regions. Each peer exports its own view of routing, so the routes and interconnections visible in a snapshot depend on which participating networks contribute to the collector. As such, the set of AS-level adjacencies in any collection is a lower bound on those that exist.

We collected IPv4 and IPv6 routing-table snapshots daily at 00:00 UTC from 11 RouteViews and 6 RIS collectors between September 2 and October 4, 2026. We use September 18 as the target day so that the control-plane data aligns with the traceroute campaign (Section~\ref{sec:method-phase3}), and we used the surrounding days to check if the reference day is representative. In total, we collected 9.54 billion route observations across 30 days (560 snapshots). The collection was fairly consistent over time: daily totals ranged from 285.3 to 297.5 million observations, 1.487 to 1.515 million distinct prefixes, and 138 to 142 full-table feeder ASes. Table~\ref{tab:bgp-collectors} in Appendix lists each collector’s contribution, which varies by more than an order of magnitude with the number and size of its peers.

Different peers can select different paths to the same prefix. Rather than reducing each prefix to a single representative path, we keep every peer's path as a separate observation.
We treated each routing-table entry as one route observation, identified by its collector session, destination prefix, and AS path. A collector session is the combination of the collector, peer ASN, and peer IP address. A network that feeds several collectors, or feeds one collector from several routers, therefore contributes an observation through each session. We removed consecutive duplicate ASNs introduced by AS-path prepending and excluded routes containing \texttt{AS\_SET} or confederation segments, which do not represent a single, unambiguous sequence of ASNs. On the reference day this removed 43,321 observations (0.015\%), leaving 289.3 million observations across 1.50 million prefixes.

\subsection{Phase 3: Tracing Data-Plane Paths}
\label{sec:method-phase3}
\begin{table}[!t]
\centering
\small
\setlength{\tabcolsep}{4pt}
\begin{tabular}{@{}lrrr@{}}
\toprule
\textbf{Region} & \textbf{Probes} & \textbf{Targets} & \textbf{Traceroutes} \\
\midrule
North America       & 200 (3)     & 298 (3)     & 11,749 (3.0\%) \\
\quad United States & 88          & 99          & 3,913 (1.0\%) \\
Asia                & 200 (31)    & 2,422 (36)  & 95,545 (24.4\%) \\
Europe              & 200 (40)    & 3,703 (47)  & 145,610 (37.2\%) \\
Latin America       & 200 (28)    & 1,499 (32)  & 59,023 (15.1\%) \\
Africa / Mid.\ East & 200 (46)    & 2,008 (57)  & 79,419 (20.3\%) \\
\midrule
Total               & 1,000 (148) & 9,930 (175) & 391,346 \\
\bottomrule
\end{tabular}
\caption{Traceroute Coverage by Region. Probe and target counts are shown with the number of countries in parentheses. Traceroute counts include the percentage of all 391,346 analyzed measurements.}
\label{tab:traceroute-regions}
\end{table}

We complemented the BGP control-plane view with live traceroute measurements to observe the data-plane paths followed by packets between geographically distributed source and destination networks. We ran our traceroutes on RIPE Atlas~\cite{ripeAtlas}. However, as its probes are unevenly distributed across countries and ASes and its measurements draw on a finite credit budget, we carefully selected sources and destinations in an effort to cover as many distinct networks and countries as possible. Spreading measurements across ASes avoids traceroutes that repeat the same AS-level paths, because probes and destinations within the same AS usually reach other networks through the same upstreams.

\myparagraph{Probe selection}
We examined the connected IPv4 probes in a September 13, 2026 Atlas snapshot and grouped them into five regions: North America, Europe, Asia (including Oceania), Latin America, and Africa and the Middle East. From each region we selected 200 probes. We allowed only one probe per ASN, so that vantage points were spread across as many networks as possible, and capped each country at 100 source ASes, so that probe-rich countries did not dominate their region. We then screened each candidate by running traceroutes to a set of reference hosts and dropped probes that returned no results or consistently reported little path information. The final pool contained 1,000 probes in 1,000 ASes across 148 countries.

\myparagraph{Target selection}
We built a target sampling frame from routed IPv4 prefixes and their origin ASNs, assigning each prefix a country when at least two of IP2Location, MaxMind, and IPinfo agreed~\cite{ip2location,maxmind,ipinfo}. We excluded cloud and CDN prefixes to focus on networks serving local users rather than globally distributed infrastructure. We then retained the 175 countries with at least 100 eligible prefixes, which together hold more than 99\% of all eligible prefixes. Within each country, we selected up to 100 targets by sampling origin ASNs, weighting each ASN by its number of eligible prefixes and sampling without replacement. For each selected ASN, we probed randomly chosen addresses within its eligible prefixes using ICMP, retaining the first responsive address whose geolocation matched the assigned country and whose prefix was not listed as anycast. When no address in a selected ASN met these criteria, we moved on to the next sampled ASN. Note that an ASN with eligible prefixes in several countries can contribute one target in each. The resulting target pool contains 9,930 IPv4 addresses across 175 countries and 9,281 distinct ASNs (Table~\ref{tab:traceroute-regions} gives detailed counts by region).

\begin{figure}[!t]
  \centering
  \includegraphics[width=\columnwidth]{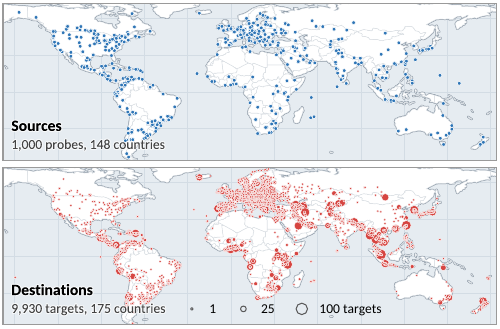}
  \caption{Traceroute Probes and Targets.}
  \label{fig:tracerout-setup}
\end{figure}

We paired each target with probes from outside its own region, so that measurements concentrated on interregional paths rather than on connectivity within a region. For each target, we randomly selected ten probes from each of the other four regions, giving 40 source perspectives per destination. This design kept destination coverage broad, since every target received the same number of sources, while ensuring that each one was observed from several distinct parts of the world. Across the 9,930 targets, this design amounted to 397,200 traceroutes.
Because targets are capped per country, regions contribute very different numbers of targets and traceroutes (Table~\ref{tab:traceroute-regions} in Appendix).

We ran the measurements on September 17–18, 2026 as one-off IPv4 ICMP Paris traceroutes. Each traceroute sent two packets per hop, waited up to four seconds for a response, and stopped after 32 hops. Of the 397,200 traceroutes we requested, 391,346 (98.5\%) returned a result. Coverage of the design was nearly complete: all 1,000 probes contributed results, and every target was reached by between 35 and 40 of its assigned probes, with a median of 40.
Of these 391K traceroute runs, the destination replied in 94.2\% of them; still, we kept the remaining traces because the adjacencies we study can appear before the point where a trace stops.

\subsection{Phase 4: Experimental Route Exclusion}
\label{sec:method-phase4}

\begin{figure}[!t]
  \centering
  \includegraphics[width=\columnwidth]{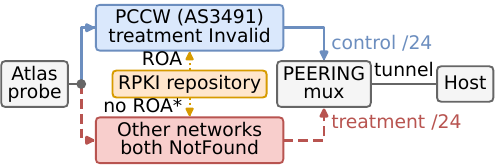}
  \caption{Route-Exclusion Design. Our RPKI repository gives the targeted network's RPs an invalid ROA for the treatment /24.}
  \label{fig:route-exclusion}
\end{figure}

Our BGP and traceroute measurements characterize existing interconnections but cannot reveal \textit{how routing would change} if a covered network were excluded. One alternative is to simulate rerouting on an inferred AS topology under valley-free routing policies, but inferred topologies miss many peering links~\cite{roughan2011ten}, observed routes often deviate from these policies~\cite{anwar2015interdomain}, and a simulation cannot measure latency. Directly removing interconnections, on the other hand, would require cooperation from network operators and could disrupt operational traffic. We therefore conducted a controlled experiment using two prefixes, selectively preventing a covered network from carrying the route to one prefix (treatment) while leaving the route to the other unaffected (control) (Figure~\ref{fig:route-exclusion}). By comparing paths to both destinations from the same probes, we were able to measure how network exclusion affects routing paths and performance.

\myparagraph{Experimental setup}
We used the PEERING testbed~\cite{schlinker2019peering}, which provides BGP connectivity through routers at multiple announcement sites (muxes). PEERING allocated two /24 prefixes for our experiment, one treatment and one control. We assigned an address from each prefix to the same experimental host, reachable through tunnels from the announcement sites. At each mux, we announced both prefixes from AS47065 through the same router, ensuring that they share the same origin, announcement location, and destination host (Figure~\ref{fig:route-exclusion}). We operated one mux at a time, withdrawing both prefixes and updating the host's return tunnel before moving to the next site. We conducted the experiment across 11 PEERING muxes with different upstream and peering connectivity: six Vultr locations, one Cloudflare site, three university or regional-network sites, and one Internet exchange. We visited eight muxes once and revisited the ones in Mexico City, Los Angeles, and Silicon Valley throughout the day to assess temporal consistency. At each visit, we conducted five rounds of paired ping and traceroute measurements to both destinations from 1,794 RIPE Atlas probes selected for Asia-Pacific coverage.

\myparagraph{Selective route exclusion}
We adopted RScope's RP-targeted invalidation technique~\cite{li2026rscope} to make the covered network reject the treatment route, as shown in Figure~\ref{fig:route-exclusion}. This technique requires that the covered network enforce Route Origin Validation (ROV). Specifically, we served only the covered network’s Relying Parties (RPs) an invalidation package containing a Route Origin Authorization (ROA) that authorizes an incorrect origin AS for the treatment prefix. As a result, the covered network's routers classified the treatment route as RPKI Invalid and rejected it. In contrast, RPs in other networks received a neutral package without this ROA, so those networks classified the route as NotFound and continued to accept it. The control prefix remained NotFound for all RPs. This design allows us to compare paths with and without the covered network carrying the route, without modifying its operational interconnections. All RPKI modifications were restricted to our experimental prefixes.

\myparagraph{Target network}
The technique requires the target network to enforce ROV, so that it rejects the routes its RPs classify as Invalid. Four covered networks account for 94.2\% of the S2--US carrier adjacency observations in BGP\footnote{Excluding RETN, which the FCC listed after our experiment.} (Section~\ref{sec:result2}): PCCW (AS3491), China Mobile International (AS58453), China Telecom (AS4134), and China Unicom (AS4837). Of these, only PCCW is protected against RPKI-invalid routes in RoVista's measurements~\cite{li2023rovista}.
Therefore, we targeted PCCW in this experiment.

\myparagraph{Analysis}
We focused on probe--mux pairs whose control traceroutes traversed PCCW
and showed a direct adjacency with a US carrier, representing paths relevant to the proposed restriction.
We compared treatment and control RTTs using the minimum RTT from each two-packet ping and reported the median difference across rounds in which both destinations respond.
We also compared observed treatment and control AS paths and router-level hop counts to identify replacement networks and routing changes. As a baseline, we examined PCCW-independent paths, which should not be directly affected by the selective exclusion.

\myparagraph{Limitations}
Our RPKI-based experiment excludes PCCW from carrying a route to our treatment prefix rather than selectively removing its interconnections with US carriers.
Reproducing depeering would require operators to modify their operational peering and transit relationships, which is infeasible for an independent measurement study.
The experiment conducted here therefore corresponds to a restriction under which US carriers avoid PCCW both directly and indirectly through other networks, the broader reading of the FCC's NPRM.
We discuss other limitations in Section~\ref{sec:limitations}.
\section{Results}
We identify the networks and interconnections covered by the FCC's proposal, examine the challenges of complying with a broad interconnection ban, and measure how routing and performance change when a covered network is removed.
\begin{figure}[!t]
  \centering
  \includegraphics[width=\columnwidth]{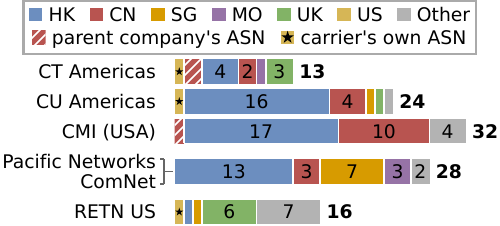}
  \caption{\textbf{Distribution of Affiliate ASNs by Corporate Relationship and Registration Country.} Pacific Networks and ComNet share the same CITIC family.}
  \label{fig:result-covered-geo}
\end{figure}

\subsection{Which networks are covered?}
\label{sec:result1}

We first identify which networks fall under the proposed exclusion across the NPRM's different scopes, from the Covered List entities to their affiliates and networks registered in foreign-adversary jurisdictions. We then assess how reliably existing registry data identifies these networks, to estimate how many networks a US carrier relying on these records would be able to identify.
\begin{figure}[!t]
  \centering
  \includegraphics[width=\columnwidth]{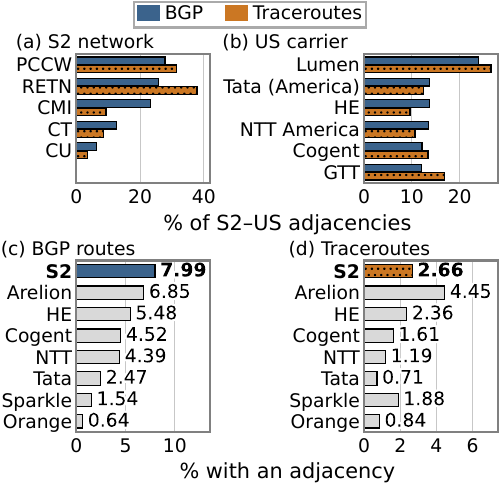}
  \caption{Prevalence and Concentration of Covered–US Carrier Adjacencies. (a–b) Distribution of observed adjacencies across covered networks and US carriers. (c–d) Comparison with major global transit providers.}
  \label{fig:result-s2-edge}
\end{figure}

We find that the six Covered List entities hold three public ASNs: AS36678 (China Telecom Americas), AS19174 (China Unicom Americas), and AS14947 (RETN US LLC). The remaining three carriers---China Mobile International (USA) Inc., Pacific Networks Corp., and ComNet (USA) LLC---have no directly registered public ASNs in the dataset. Adding the NPRM's affiliate clause raises the count to 113 ASNs, as shown in Figure~\ref{fig:result-covered-geo}. The additions consist of national backbones (China Telecom AS4134 and AS4809, China Unicom AS4837 and AS9929, China Mobile AS9808) and their overseas affiliates, along with networks in which the parents hold at least a 10\% stake through documented ownership chains. Of these, 107 ASes are registered outside the US.

Further extending the exclusion to networks registered in any foreign-adversary jurisdiction yields 14,471 ASNs. China (including Hong Kong and Macau) account for 7,878 and Russia for 5,742; Iran, Cuba, and North Korea together contribute fewer than 900. This set is 128 times the affiliate set, and it is defined by registration country alone, so it includes every Chinese university, enterprise, and regional ISP alongside the carriers the Covered List names.

Identifying networks covered by the affiliate clause is considerably harder than identifying those covered by registration country. Registries record the organization assigned to an ASN and its contacts, but not its corporate ownership. Registrants voluntarily supply and update this information themselves. Only 3 of the 113 affiliate ASNs are registered under the names of the Covered List carriers. The remaining 110 would be missed by a search using those carriers’ names alone. Even searching for affiliates identified through ownership filings produces errors that require manual verification (of the 125 candidate ASNs, 12 are false matches). Registry records also may contain inconsistent information, e.g., following acquisitions (AS17560, which lists Pacific Internet with Telstra's contacts). 

\keyinsight{The covered networks expand to 113 ASNs including affiliates, and 14,471 under the broadest foreign-adversary clause.}

For the rest of our analysis, we focus on the affiliate set (S2) and limit the US side to carriers, reflecting the narrowest interpretation of which networks the proposal would reach.

\subsection{How much routing is affected?}
\label{sec:result2}
\begin{figure}[!t]
  \centering
  \includegraphics[width=\columnwidth]{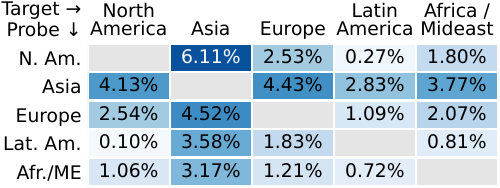}
  \caption{Regional Distribution of traceroutes that contain a Covered-US (S2-US carrier) adjacency.}
  \label{fig:result-probe-region-pairs}
\end{figure}
We examine the extent of interconnections between US carriers and covered networks using BGP data and traceroute measurements, identifying the AS adjacencies, routes, and networks the proposed exclusion could affect. For this, we count an \textit{AS adjacency} when an S2 network and a US carrier appear consecutively in a BGP AS path or traceroute. We count each distinct S2--US carrier AS pair observed in at least one route as an AS link.

\mypara{The FCC's proposal would affect 7.99\% of the BGP routes and 2.66\% of traceroutes we observed.}
23.1 million of 289.3 million (7.99\%) BGP observations and 10,427 of 391,346 (2.66\%) traceroutes contain an S2--US carrier adjacency, that the proposal could restrict. These shares reflect different views of routing: BGP captures routes advertised to collectors, while traceroutes capture paths between our probes and destinations, with some adjacencies potentially obscured by unresponsive hops. 

\mypara{The observed S2--US carrier adjacencies are comparable in prevalence to those of major global transit providers.} To better contextualize our findings, we compare the S2--US carrier adjacencies with those between US carriers and major global transit providers (Figure~\ref{fig:result-s2-edge}c--d). In BGP, S2 exceeds Arelion (6.85\%), Hurricane Electric (5.48\%), Cogent (4.52\%), NTT (4.39\%), Tata (2.47\%), etc. In traceroutes, S2 falls between Arelion (4.45\%) and Hurricane Electric (2.36\%). Thus, S2--US carrier adjacencies are about as prevalent as those of a single large global transit provider.

\mypara{A small number of networks account for most S2--US carrier adjacency observations.} We identify 421 distinct S2--US carrier AS links involving 27 covered ASNs and 219 US carriers, corresponding to a total of 23.1 million BGP observations. However, their prevalence is highly concentrated. Five US carriers account for 76.7\% of these observations: Lumen (23.9\%), Tata (America) (13.6\%), Hurricane Electric (13.6\%), NTT America (13.5\%), and Cogent (12.1\%). The covered S2 side is even more concentrated, with five networks accounting for 95.7\%: PCCW AS3491 (27.9\%), RETN AS9002 (25.7\%), China Mobile International AS58453 (23.2\%), China Telecom AS4134 (12.6\%), and China Unicom AS4837 (6.3\%). Traceroutes identify many of the same US carriers, although their relative shares differ (Figure~\ref{fig:result-s2-edge}a--b).

\mypara{S2--US carrier interconnections extend well beyond US--China routes, appearing on up to 4.52\% of traceroutes between other regions.}
Among traces from North America to Asia, 6.11\% contain such an adjacency, compared with 4.13\% from Asia to North America, as expected for paths between the regions where the US carriers and most covered networks are based. However, we also observe adjacencies in traces between Asia and each of three other regions, ranging from 2.83 to 4.52\% (Figure~\ref{fig:result-probe-region-pairs}). Restricting these interconnections could therefore reroute traffic between countries the proposal does not directly implicate.
\begin{table}[!t]
\centering
\small
\setlength{\tabcolsep}{4pt}
\renewcommand{\arraystretch}{1}

\begin{tabularx}{\columnwidth}{
  @{}
  >{\raggedright\arraybackslash}X
  r
  r
  @{}
}
\toprule
\textbf{Inferred relationship} &
\textbf{AS links} &
\textbf{Adjacency obs.} \\
\midrule
Peer-to-peer                     & 275 (65.3\%) & 58.3\% \\
US carrier provides transit to S2 & 64 (15.2\%) & 40.3\% \\
S2 provides transit to US carrier & 47 (11.2\%) & 1.3\% \\
Unknown                          & 35 (8.3\%)   & negligible \\
\bottomrule
\end{tabularx}

\caption{Business Relationships Between Covered Networks and US Carriers.}
\label{tab:as-relationships}
\end{table}

\keyinsight{S2--US carrier adjacencies are about as prevalent as those with a single large transit provider. Although these adjacencies are concentrated among a handful of large carriers, they occur on paths spanning multiple regions, including paths between regions outside Asia and North America. Even under its narrowest reading, an interconnection ban could therefore have routing consequences beyond the carriers and countries directly targeted by the proposal.}

\subsection{Can US carriers comply w/ a broad ban?}
\label{sec:result3}
The NPRM considers prohibiting both direct and indirect interconnections with covered networks. Commenters question how US carriers could implement such a restriction, particularly when they cannot fully observe or control routing beyond their immediate neighbors. We examine the commercial relationships and geographic locations of existing direct interconnections as well as the routes with indirect interconnections.

\begin{figure}[!t]
  \centering
  \includegraphics[width=\columnwidth]{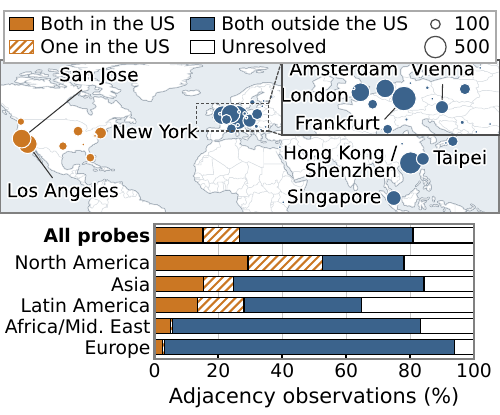}
  \caption{Where Covered--US Carrier Handoffs Occur. Top: adjacency observations whose two routers are placed in the same city. Bottom: Observations by the region of the observing probe.}
  \label{fig:result-handoff-locations}
\end{figure}

\mypara{Most observed S2--US carrier interconnections involve peering or US carriers providing transit to covered networks.}
We use CAIDA's AS relationship dataset~\cite{caidaASRel} to infer the business relationships underlying observed S2--US carrier links. As shown in Table~\ref{tab:as-relationships}, peering links account for 58.3\% of BGP adjacency observations, while relationships in which US carriers provide transit to an S2 entity account for another 40.3\%. In contrast, relationships in which S2 provides transit to US carriers account for 11\% of distinct links but only 1.3\% of adjacency observations.

Severing these links would have different implications depending on their commercial relationships. Peering generally allows networks to exchange traffic without per-unit transit charges, while transit involves one network paying another for broader connectivity. Ending a peering relationship could require purchasing alternative transit, while terminating a relationship in which a US carrier provides transit to S2 could mean losing a customer. Conversely, US carriers purchasing transit from S2 would need to replace their upstream connectivity. So overall, severing these interconnections would likely raise costs for US carriers.

\begin{figure}[!t]
  \centering
  \includegraphics[width=\columnwidth]{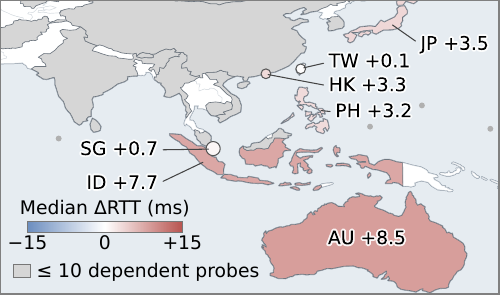}
  \caption{Latency Changes by Probe Location After PCCW Exclusion. Each label gives a location's median, over its probes, of the per-probe median RTT change.}
  \label{fig:result-drtt-country}
\end{figure}

\mypara{Most observed S2--US carrier adjacencies are located outside the United States.} We geolocate both router interfaces for each observed adjacency using RTT constraints, router hostnames, RIPE IPmap, and IPinfo. Each observing probe constrains an interface to a disk of radius \(150\) km per millisecond of minimum RTT, plus a \(100\)-km margin. If these constraints establish whether an interface lies inside or outside the US, we use that classification. Otherwise, we accept a location from the remaining sources only if they agree on the US/non-US classification and the location satisfies every probe's RTT constraint. Adjacencies with either interface unresolved remain unclassified. 
\begin{figure*}[!t]
  \centering
  \includegraphics[width=\textwidth]{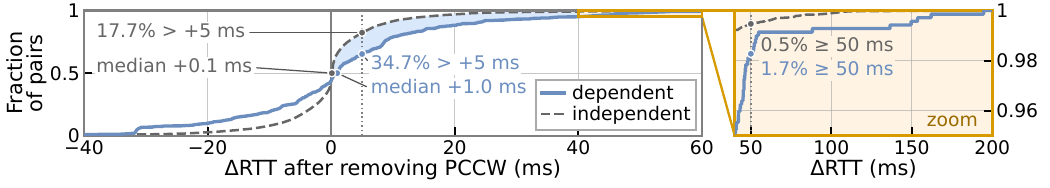}
  \caption{Latency Changes After PCCW Exclusion. RTT differences for the 694 PCCW-dependent and 16,108 independent probe–site pairs, showing the overall distribution (left) and large latency increases ($\geq 40$ ms, right).}
  \label{fig:result-rtt}
\end{figure*}

As shown in Figure~\ref{fig:result-handoff-locations}, of the 10,538 adjacency observations, 54.3\% have both routers outside the United States, compared with 15.2\% entirely within the country and 11.4\% crossing into it. 
These findings show that a ban on domestic interconnection facilities would leave most of the observed S2--US carrier adjacencies unaffected, as they occur outside the United States.

\mypara{Direct interconnections do not account for every route traversing both S2 networks and US carriers.} S2 networks appear as transit on 12.26\% of BGP observations and 8.82\% of traceroutes. Both an S2 transit network and a US carrier appear on 6.22\% of BGP observations and 3.64\% of traceroutes. Although most contain a direct S2--US carrier adjacency, 0.30\% of BGP observations and 1.22\% of traceroutes contain both \textit{without} an observed direct adjacency. These indirect paths highlight the challenges of complying with a broad interconnection ban: US carriers can control their direct relationships, but have limited visibility into and control over how other networks route traffic through covered entities.

\keyinsight{A broad interconnection ban could disrupt existing peering and transit relationships, potentially increasing costs for US carriers. Indirect routing and interconnections located abroad further complicate compliance.}

\subsection{How much slower is the rerouted path?}
\label{sec:result4}
\label{results-latency}

Commenters responding to the NPRM warn that prohibiting direct interconnections with the covered networks could increase latency.
To examine the potential latency consequences, we conduct a controlled rerouting experiment focused on PCCW, which accounts for the largest share (27.9\%) of observed S2--US carrier adjacencies in our BGP measurements. By comparing paths with and without PCCW, we measure how removing a major covered network changes latency across source networks and destinations.
Applying the path-dependency criteria in Section \ref{sec:method-phase4} yields 694 PCCW-dependent probe--site pairs from 194 source networks across 10 sites. These paths contain a direct adjacency between PCCW and a US carrier, potentially subject to the proposed restriction.

\begin{figure}[!t]
  \centering
  \includegraphics[width=\columnwidth]{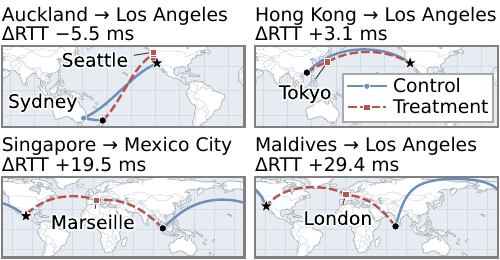}
  \caption{Example routing path changes between the Control and Treatment experiments.}
  \label{fig:result-rtt-case-study}
\end{figure}

\mypara{Removing PCCW increases latency by more than 5~ms for about a third of probe--site pairs.} Figure~\ref{fig:result-rtt} compares the RTT changes of the 694 dependent pairs with those of 16,108 independent pairs whose paths never traverse PCCW (as control). Across the dependent pairs, the median change is +1.0~ms and the 90th percentile is +23.4~ms. Using a ±5~ms threshold, 241 pairs (34.7\%) become slower, which is twice the share of probes whose paths are independent.
Large increases are uncommon: only 1.7\% slow by at least 50~ms (vs. 0.5\% of independent pairs). Thus, the 50--150~ms of added latency that some commenters assumed~\cite{chen2026} occurs in our experiment, but in the tail rather than as the typical response to rerouting.

Latency changes vary substantially across destinations. Vultr Mexico has the largest sample, with 176 of 388 pairs slowing by more than 5 ms, a median increase of 3.6 ms, and a 90th-percentile increase of 28.3 ms. Clemson also shows consistent slowdowns: 20 of 38 pairs become slower, with median increases of 6.0 ms. At Los Angeles, Silicon Valley, ISI, UFMG, and Toronto, median changes remain within 1 ms of zero.
Outside Vultr Mexico and Clemson, 16.8\% of pairs slow by more than 5~ms, about the same share as independent pairs at those sites (17.9\%). Latency changes also vary by source. By probe location, the median change ranges from +8.5~ms in Australia and +7.7~ms in Indonesia to near zero in Singapore and Taiwan (Figure~\ref{fig:result-drtt-country}).

For some probe--site pairs, excluding PCCW instead reduces latency, which shows that an existing route through a covered network need not be the fastest available path.
Figure~\ref{fig:result-rtt-case-study} shows four example paths through PCCW. Without PCCW, a path from Auckland to Los Angeles becomes 5.5~ms faster through Arelion, whereas a path from Hong Kong to Los Angeles moves to NTT through Tokyo (+3.1~ms), and paths from Singapore to Mexico City and from the Maldives to Los Angeles detour through Marseille (+19.5~ms) and London (+29.4~ms), respectively.

\keyinsight{Removing PCCW increases latency by more than 5 ms for about one-third of the probe--site pairs, although the typical increase is small. The 50–150 ms of added latency anticipated in the NPRM comments occur in our experiment, but only on a small fraction of paths.}

\subsection{How do path length \& visibility change?}
\label{sec:result5}
Commenters responding to the NPRM raise concerns that prohibiting interconnection with covered networks could lengthen routing paths, shift interconnections to foreign hubs or less accountable intermediaries, and reduce path diversity. We examine how paths change when PCCW is excluded and which networks appear on the replacement paths. We use the same probe--site pairs as the latency experiment from Section ~\ref{results-latency}.
\begin{figure}[!t]
  \centering
  \includegraphics[width=\columnwidth]{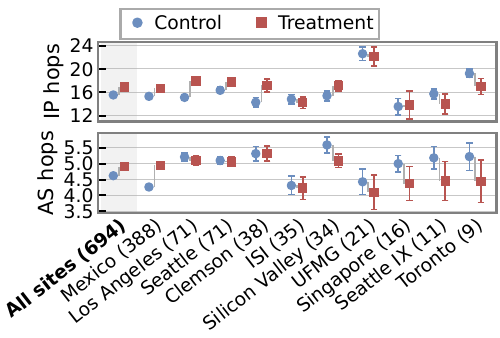}
  \caption{Path length in Control vs. Treatment. Mean path length to each experimental site with PCCW (control) and without PCCW (treatment), in IP-level router hops (top) and AS-level hops (bottom).}
  \label{fig:result-path-length}
\end{figure}

\begin{figure}[!t]
  \centering
  \includegraphics[width=\columnwidth]{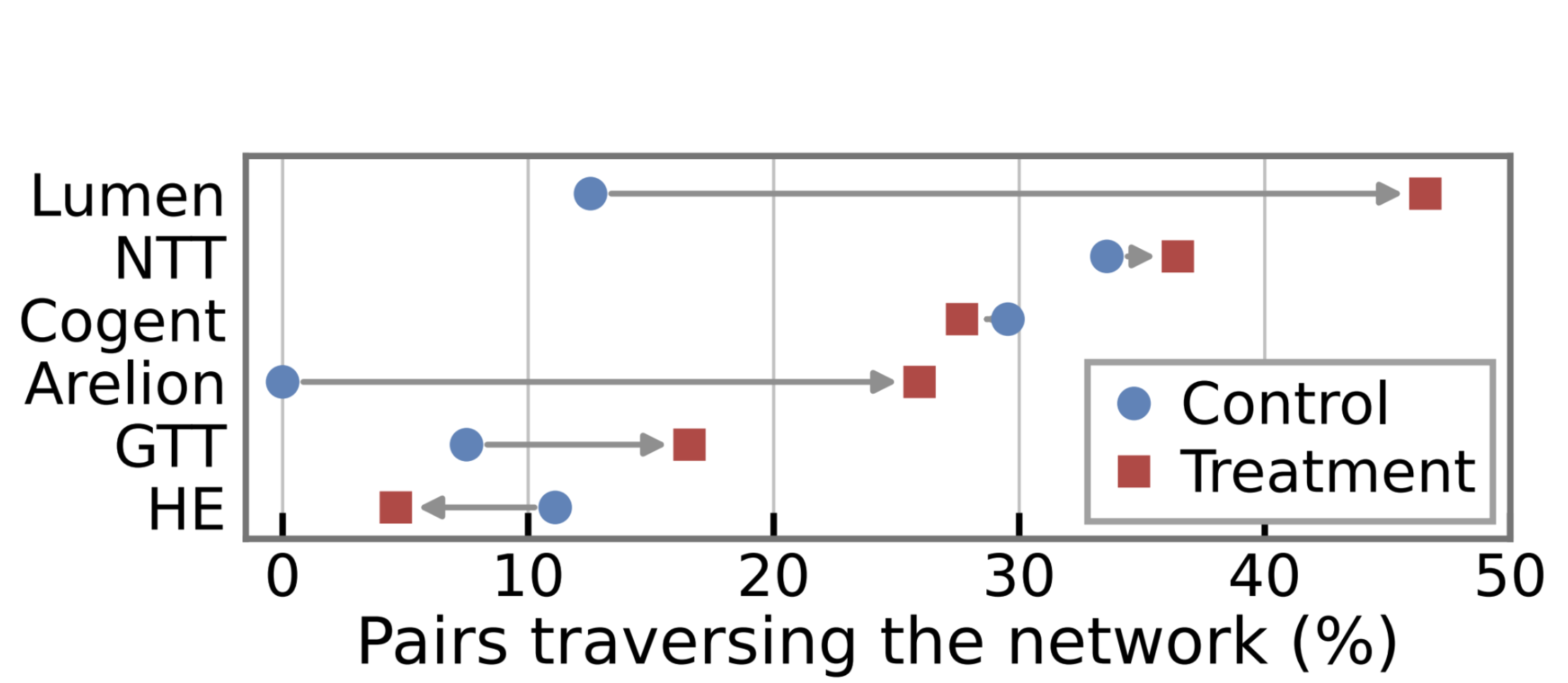}
  \caption{Transit Networks in Control vs. Treatment.}
  \label{fig:result-org-presence}
\end{figure}

\mypara{Removing PCCW introduces new networks on 93.4\% of observed replacement paths, with the median path length increases by one hop.}
To identify where paths go after PCCW is excluded, we compare each probe's most common control and treatment AS paths and identify networks present only in the treatment path. Of 694 probe--site pairs, 648 introduce at least one new AS. Lumen appears on 320 replacement paths (46.1\%), followed by Arelion on 180 (25.9\%), GTT on 72 (10.4\%), NTT on 60 (8.6\%), Tata on 26 (3.7\%), and Cogent on 17 (2.4\%). Figure~\ref{fig:result-org-presence} shows that the shift by providers.
Several of these providers---Lumen, NTT, GTT, Cogent and Tata---also account for substantial shares of the S2–US carrier adjacencies observed in our earlier BGP measurements.

In most cases, the change is a substitution rather than an expansion of the AS-level path. At the organization level, 483 probe--site pairs introduce exactly one new organization, often replacing PCCW with Lumen (255 pairs) or Arelion (113 pairs). Another 84 introduce no new organization: PCCW drops out and traffic continues through networks already on the path.
We also measure the change in router-level path length using the difference in destination hop counts between treatment and control. For each probe, we report the median difference across rounds in which both destinations respond. Across 692 probe--site pairs, the replacement path gains a median of one router hop.

\mypara{Removing PCCW moves where traffic changes hands.} At the five Vultr sites, we locate where each path enters the carrier that delivers it to the site (PCCW in the control, its replacement in the treatment), using router hostnames and RTT constraints. Before removal, 549 of 580 probe--site pairs (94.7\%) leave PCCW in the destination's own country in North America, usually in the destination metro. 

Excluding PCCW, in comparison, moves about one in three handoffs (186 of 580) out of the destination's country, including 119 to hubs outside North America---i.e., moved from the destination's country to a hub abroad. Most of the new handoffs are with the large transit providers identified above.

\keyinsight{Excluding PCCW introduces new networks on 93.4\% of dependent paths, while adding a median of one router hop. Yet nearly one in three observed replacement handoffs shifts to a foreign hub.}

\section{Related Work}
Prior work has examined the consequences of removing interconnection relationships through both modeling and measurement. Wu et~al. modeled routing failures, including Tier-1 depeering, and showed that routing policies can prevent connectivity even when alternative physical paths exist~\cite{wu2007routing}. Studies of the Hurricane Electric--Cogent dispute~\cite{saluja2022dns,baltra2026partial} documented persistent partial IPv6 reachability, while Liu et al.~\cite{liu2025cogent} examined Cogent's withdrawal from Russian networks using BGP observations. These studies establish how depeering affects routing and reachability, but offer limited evidence of how end-to-end paths and performance change when a particular carrier is deliberately excluded. We examine these effects using a controlled intervention via selective RPKI exclusion, comparing paths to experimental destinations with and without a specific network.

Furthermore, previous studies have measured how geopolitical events reshape Internet routing and interconnection. Chatzivasileiou et~al. documented changes in peering relationships following Russia's invasion of Ukraine, while Jain et~al. examined changes in Internet routing and performance during the conflict~\cite{chatzivasileiou2024peering,jain2022ukraine,ramesh2023ukraine}. Such studies provide valuable evidence of how networks respond to geopolitical disruptions, but necessarily examine changes \textit{after} they occur. Our work addresses an earlier stage of policy intervention: measuring the reach and potential routing consequences of a proposed restriction while its scope remains open to public input.

\section{Discussion}
\label{sec:discussion}
\label{sec:limitations}

\mypara{Limitations.}
Our analysis relies on public data that is incomplete and sometimes inconsistent about network ownership, interconnection, and router location, and the operator-held records that could validate it are not generally public.
We mitigate these gaps by verifying every candidate affiliate against registry records and corporate disclosures, and by cross-validating carrier classifications and RTT-based router geolocation.

\textit{Our view of routing is partial}, because BGP collectors observe only the routes that participating networks export, which leaves some private interconnections invisible, and because RIPE Atlas offers uneven vantage-point coverage. We reduce these gaps by collecting BGP data from 17 collectors and by distributing probes across networks and countries.

Finally, beyond the design limitation noted in Section~\ref{sec:method-phase4}, our experiment excludes a single prevalent covered network (PCCW), so it does not capture the effects of simultaneous depeering, network-wide traffic redistribution and congestion, or longer-term routing adjustments.

\mypara{Identifying covered networks.}
The NPRM points to the Robocall Mitigation Database as a model~\cite{fcc2026nprm}, in which the FCC lists the providers that carriers should not accept traffic from. Other mandates likewise give networks the exact identifiers to act on, such as the domains named in a UK court order for site blocking~\cite{newzbin2} and the IP addresses that Italy's communications regulator passes to ISPs for blocking~\cite{sommese2025}.

Our measurements indicate that implementing the proposed ban would require a comparable database of ``covered'' networks, because the ambiguity in the proposal's scope compounds the difficulty of translating legal entities into the identifiers that networks use (e.g. ASNs). Across the readings that we measured, the covered set spans nearly four orders of magnitude, from 3 ASNs to 14,471 (Section~\ref{sec:result1}). Without such a database, the potential impact of the ban is difficult to assess, and enforcement may diverge between carriers. A database compiled from registry records would, however, inherit their errors, and who maintains the database and how entries are verified/contested would shape the scope of the rule. Therefore any efforts to come up with such a database must be in coordination with US carries and account for their private peering.

\mypara{What a ban adds to existing practices.}
Operators have so far acted against specific networks after documented incidents. For example, Bitcanal lost its transit providers within two weeks of a public account of its prefix hijacking~\cite{madory2018bitcanal}. The FCC previously reasoned that the voluntary security measures of MANRS (Mutually Agreed Norms for Routing Security) are only ``as effective as the commitment of all concerned ISPs in adopting them''~\cite{fcc2021chinaTelecom}. The benefit of a regulatory mandate could accordingly be uniform adoption of a ban among all US carriers. This uniformity, however, also means that any misinterpretation or imprecise language in the rule would affect all carriers at once. A safe approach for the FCC is therefore a case-by-case analysis that can establish which of the risks cited in the FCC's proposal would be reduced by uniform adoption, and which ones existing practices have already addressed. Such an analysis would give the rulemaking evidence on benefits to weigh against the costs measured in this paper.

\mypara{Relocating the adjacency.}
A ban limited to direct interconnection would move the adjacency with a covered network to an intermediary, since covered networks would still need a path to US destinations.
When we removed PCCW from the path, the replacement carrier picked up the traffic in the Asia-Pacific, mainly in Singapore and Japan (Section~\ref{sec:result5}).
If interconnecting with a covered network poses a national security risk, as the NPRM argues, the intermediary then bears that risk, and the protection that the rule seeks for US networks depends on how a carrier in a third country filters and monitors the adjacency.
The third country then faces the question that the FCC faces now. It can accept that position, or it can adopt a similar rule, in which case the adjacency moves again.

Such a ripple of adoptions would leave covered networks and the networks of adopting states reachable end to end but exchanging traffic only through a shrinking set of intermediaries. The effects of a ban limited to direct interconnection would, therefore, depend not only on the FCC and US carriers, but also on how carriers and regulators in other countries respond. 
\section{Conclusion}
We present the first systematic analysis of the reach and effects of the FCC's NPRM, which proposes restricting US carriers from interconnecting with entities on the Covered List and their affiliates~\cite{fcc2026nprm}. Our results show that the implicated networks extend well beyond the named carriers, going well beyond US--China traffic. The covered set varies widely by definition and is difficult to identify, the affected interconnections are widespread but highly concentrated, and rerouting around even one covered network changes which networks carry the traffic and shifts some handoffs abroad. The proposal's consequences therefore depend heavily on how covered entities and prohibited interconnections are defined, and any ambiguity could lead carriers to over-comply, disconnecting from far more networks than the FCC intends. 

If the FCC proceeds with the interconnection ban, it should explicitly identify the covered networks by organization name and clarify what constitutes direct or indirect interconnection.
Such definitions could come from a joint task force of the FCC, US carriers, the regional Internet registries (e.g., ARIN, RIPE NCC, and APNIC), and members of the IETF technical community.
We hope these findings inform the NPRM and encourage independent measurement of future proposals before they take effect.

\bibliographystyle{ACM-Reference-Format}

\bibliography{references}

@misc{fccCoveredList2026,
  author       = {{Federal Communications Commission}},
  title        = {List of Equipment and Services Covered by Section 2 of the Secure Networks Act},
  howpublished = {\url{https://www.fcc.gov/supplychain/coveredlist}},
  year         = {2026},
}

@misc{fcc2021chinaTelecom,
  author = {{Federal Communications Commission}},
  title = {China Telecom (Americas) Corporation: Order on Revocation and Termination},
  year = {2021},
  url = {https://docs.fcc.gov/public/attachments/FCC-21-114A1.pdf}
}

@misc{eu2022rt,
  author       = {{Council of the European Union}},
  title        = {{Council Regulation (EU) 2022/350 of 1 March 2022
                  amending Regulation (EU) No 833/2014 concerning
                  restrictive measures in view of Russia's actions
                  destabilising the situation in Ukraine}},
  year         = {2022},
  howpublished = {Official Journal of the European Union, L 65, pp. 1--4},
  url          = {https://eur-lex.europa.eu/eli/reg/2022/350}
}

@techreport{epifanova2020sovereign,
  author      = {Epifanova, Alena},
  title       = {Deciphering Russia's ``Sovereign Internet Law'':
                 Tightening Control and Accelerating the Splinternet},
  institution = {German Council on Foreign Relations (DGAP)},
  year        = {2020},
  url         = {https://dgap.org/en/research/publications/deciphering-russias-sovereign-internet-law}
}

@misc{caidaAs2Org,
  author = {{CAIDA}},
  title = {The CAIDA UCSD AS to Organization Mapping Dataset},
  year  = {2026},
  url = {https://www.caida.org/catalog/datasets/as-organizations/},
}

@misc{xu2025asint,
  author = {Yongzhe Xu and Weitong Li and Eeshan Umrani and Taejoong Chung},
  title = {{ASINT}: Learning AS-to-Organization Mapping from Internet Metadata},
  year = {2025},
  url = {https://arxiv.org/abs/2508.02571}
}

@misc{routeviews,
  author = {{University of Oregon}},
  title  = {{RouteViews Project}},
  year   = {2026},
  url    = {https://www.routeviews.org/routeviews/},
}

@misc{ripeRIS,
  author = {{RIPE NCC}},
  title  = {{Routing Information Service (RIS)}},
  year   = {2026},
  url    = {https://ris.ripe.net/},
}

@article{ripeAtlas,
  author  = {{RIPE NCC Staff}},
  title   = {{RIPE Atlas: A Global Internet Measurement Network}},
  journal = {The Internet Protocol Journal},
  year    = {2015},
  url     = {https://www-static.ripe.net/static/rnd-ui/atlas/static/page/InternetProtocolJournal-18-3.pdf}
}

@misc{caidaASRel,
  author = {{CAIDA}},
  title  = {{The CAIDA AS Relationships Dataset}},
  year   = 2026,
  url    = {https://www.caida.org/catalog/datasets/as-relationships/},
}

@inproceedings{schlinker2019peering,
  author    = {Brandon Schlinker and Todd Arnold and
               Italo Cunha and Ethan Katz-Bassett},
  title     = {{PEERING: Virtualizing BGP at the Edge for Research}},
  booktitle = {Proceedings of the 15th International Conference
               on Emerging Networking Experiments and Technologies},
  year      = {2019},
  doi       = {10.1145/3359989.3365414}
}

@inproceedings{li2026rscope,
  author = {Weitong Li and Yongzhe Xu and Mingwei Zhang and Vasileios Giotsas and Taejoong Chung},
  title = {{RScope}: Unveiling Global ROV Deployments and Dependencies in the Post-ROV Era},
  booktitle = {Proceedings of the ACM Internet Measurement Conference},
  year = {2026},
  url = {https://doi.org/10.1145/3777912.3809144}
}

@misc{congressstc2020,
  author       = {{United States Congress}},
  title        = {{Secure and Trusted Communications Networks Act of 2019}},
  year         = {2020},
  howpublished = {Public Law 116-124, 134 Stat. 158},
  url          = {https://www.govinfo.gov/content/pkg/PLAW-116publ124/pdf/PLAW-116publ124.pdf}
}

@misc{blanketorder214,
  author      = {{Federal Communications Commission}},
  title       = {{Section 214 Deregulated Entry Requirements and Streamlined Exit Requirements for Domestic Telecommunications Common Carriers}},
  institution = {Federal Communications Commission},
  year        = {1999},
  url         = {https://www.federalregister.gov/documents/1999/07/23/99-18765/section-214-deregulated-entry-requirements-and-streamlined-exit-requirements-for-domestic}
}

@misc{fcc2019chinaMobile,
  author = {{Federal Communications Commission}},
  title  = {{China Mobile International (USA) Inc.:
             Memorandum Opinion and Order}},
  year   = {2019},
  note   = {FCC 19-38, 34 FCC Rcd 3361},
  url    = {https://docs.fcc.gov/public/attachments/FCC-19-38A1_Rcd.pdf}
}

@misc{fcc2022cu,
  author       = {{Federal Communications Commission}},
  title        = {China Unicom (Americas) Operations Limited, Order on Revocation},
  howpublished = {FCC 22-9, GN Docket No.\ 20-110},
  year         = {2022},
  note         = {FCC-22-9},
  url          = {https://www.fcc.gov/document/china-unicom-americas-order-revocation}
}

@misc{fcc2022pnc,
  author       = {{Federal Communications Commission}},
  title        = {Pacific Networks Corp.\ and ComNet (USA) LLC, Order on Revocation and Termination},
  howpublished = {FCC 22-22, GN Docket No.\ 20-111},
  year         = {2022},
  url          = {https://www.fcc.gov/document/fcc-revokes-pacific-networks-comnets-telecom-service-authority-0}
}

@misc{fcc2026reach,
  author       = {{Federal Communications Commission, Office of International Affairs et al.}},
  title        = {Reach Ltd. et al., Order to Show Cause},
  howpublished = {DA 26-1291, GN Docket No.\ 26-337},
  year         = {2026},
  month        = dec,
  url          = {https://docs.fcc.gov/public/attachments/DA-26-1291A1.pdf}
}

@misc{fcc2026retn,
  author       = {{Federal Communications Commission, Public Safety and Homeland Security Bureau}},
  title        = {Placement of Certain Communications Services Provided by {RETN US LLC} on the {FCC} Covered List},
  howpublished = {DA 26-1275, WC Docket No.\ 18-89},
  year         = {2026},
  month        = dec,
  url          = {https://docs.fcc.gov/public/attachments/DA-26-1275A1.pdf}
}

@inproceedings{liu2025cogent,
  author    = {Liu, Liming and Zhang, Yuanyuan and Guo, Kun and Hou, Meijia and Xu, Mingwei and Cao, Jiahao and Gao, Xin and Li, Jiang and Fu, Yonghong},
  title     = {Assessing the Impact of {ISP} De-peering: A Case Study of {Cogent}'s Disconnection from {Russian} Networks},
  booktitle = {Proceedings of the 9th Asia-Pacific Workshop on Networking (APNet)},
  year      = {2025},
  doi       = {10.1145/3735358.3735391}
}

@article{roughan2011ten,
  author  = {Matthew Roughan and Walter Willinger and
             Olaf Maennel and Debbie Perouli and Randy Bush},
  title   = {10 Lessons from 10 Years of Measuring and
             Modeling the Internet's Autonomous Systems},
  journal = {IEEE Journal on Selected Areas in Communications},
  year    = {2011},
  doi     = {10.1109/JSAC.2011.111006}
}

@inproceedings{wu2007routing,
  author = {Jian Wu and Ying Zhang and Z. Morley Mao and Kang G. Shin},
  title = {Internet Routing Resilience to Failures: Analysis and Implications},
  booktitle = {Proceedings of the 2007 ACM CoNEXT Conference},
  year = {2007},
  doi = {10.1145/1364654.1364687},
  url = {https://doi.org/10.1145/1364654.1364687}
}

@inproceedings{saluja2022dns,
  author = {Tarang Saluja and John S. Heidemann and Yuri Pradkin},
  title = {Differences in Monitoring the {DNS} Root Over {IPv4} and {IPv6}},
  booktitle = {Proceedings of the 2022 IEEE International Conference on Big Data Computing Service and Applications (BDCAT)},
  pages = {194--203},
  year = {2022},
  doi = {10.1109/BDCAT56447.2022.00036},
  url = {https://doi.org/10.1109/BDCAT56447.2022.00036}
}

@inproceedings{baltra2026partial,
  author = {Guillermo Baltra and Tarang Saluja and Yuri Pradkin and John Heidemann},
  title = {Understanding Partial Reachability in the Internet Core},
  booktitle = {New Ideas in Networked Systems (NINeS)},
  year = {2026},
  doi = {10.4230/OASIcs.NINeS.2026.4},
  url = {https://doi.org/10.4230/OASIcs.NINeS.2026.4}
}

@inproceedings{chatzivasileiou2024peering,
  author = {Antonios Chatzivasileiou and Alexandros Kornilakis and Katerina Lionta and Georgios Nomikos and Xenofontas Dimitropoulos and Georgios Smaragdakis},
  title = {How Russia's Invasion of Ukraine Impacted the Internet Peering of the Conflicted Countries},
  booktitle = {8th Network Traffic Measurement and Analysis Conference (TMA)},
  year = {2024},
  doi = {10.23919/TMA62044.2024.10559142},
  url = {https://doi.org/10.23919/TMA62044.2024.10559142}
}

@inproceedings{jain2022ukraine,
  author = {Akshath Jain and Deepayan Patra and Peijing Xu and Justine Sherry and Phillipa Gill},
  title = {The Ukrainian Internet Under Attack: An {NDT} Perspective},
  booktitle = {Proceedings of the 22nd ACM Internet Measurement Conference},
  pages = {166--178},
  year = {2022},
  doi = {10.1145/3517745.3561449},
  url = {https://doi.org/10.1145/3517745.3561449}
}

@inproceedings{ramesh2023ukraine,
  author = {Reethika Ramesh and Ram Sundara Raman and Apurva Virkud and Alexandra Dirksen and Armin Huremagic and David Fifield and Dirk Rodenburg and Rod Hynes and Doug Madory and Roya Ensafi},
  title = {Network Responses to Russia's Invasion of Ukraine in 2022: A Cautionary Tale for Internet Freedom},
  booktitle = {32nd USENIX Security Symposium},
  pages = {2581--2598},
  year = {2023},
  url = {https://www.usenix.org/conference/usenixsecurity23/presentation/ramesh-network-responses}
}

@misc{newzbin2,
  author = {{High Court of England and Wales}},
  title = {Twentieth Century Fox Film Corp v British Telecommunications plc (No 2), [2011] EWHC 2714 (Ch)},
  year = {2011},
  url = {https://caselaw.nationalarchives.gov.uk/ewhc/ch/2011/2714}
}

@inproceedings{sommese2025,
  author = {Raffaele Sommese and Anna Sperotto and Antonio Prado and Jeroen van der Ham and Antonia Affinito},
  title = {90th Minute: A First Look to Collateral Damages and Efficacy of the {Italian} {Piracy Shield}},
  booktitle = {International Conference on Network and Service Management (CNSM)},
  year = {2025}
}

@misc{madory2018bitcanal,
  author = {Doug Madory},
  title = {Shutting down the {BGP} Hijack Factory},
  year = {2018},
  url = {https://blog.apnic.net/2018/07/12/shutting-down-the-bgp-hijack-factory/}
}

@misc{peeringdb,
  author = {{CAIDA}},
  title  = {{The CAIDA UCSD PeeringDB Dataset}},
  year   = {2026},
  url    = {https://www.caida.org/catalog/datasets/peeringdb/}
}

@misc{asrank,
  author = {{CAIDA}},
  title  = {{CAIDA AS Rank}},
  year   = {2026},
  url    = {https://asrank.caida.org/},
}

@misc{ip2location,
  author = {{IP2Location}},
  title  = {{IP2Location IP Address Geolocation Database}},
  year   = {2026},
  url    = {https://www.ip2location.com/database/ip2location}
}

@misc{maxmind,
  author = {{MaxMind}},
  title  = {{GeoIP and GeoLite IP Geolocation Databases}},
  year   = {2026},
  url    = {https://dev.maxmind.com/geoip/}
}

@misc{ipinfo,
  author = {{IPinfo}},
  title  = {{IPinfo IP Geolocation Data}},
  year   = {2026},
  url    = {https://ipinfo.io/data/ip-geolocation}
}

@inproceedings{anwar2015interdomain,
author = {Anwar, Ruwaifa and Niaz, Haseeb and Choffnes, David and Cunha, {\'I}talo and Gill, Phillipa and Katz-Bassett, Ethan},
title = {Investigating Interdomain Routing Policies in the Wild},
year = {2015},
url = {https://doi.org/10.1145/2815675.2815712},
doi = {10.1145/2815675.2815712},
booktitle = {Proceedings of the 2015 Internet Measurement Conference},
series = {IMC '15}
}

@inproceedings{li2023rovista,
author = {Li, Weitong and Lin, Zhexiao and Ashiq, Md. Ishtiaq and Aben, Emile and Fontugne, Romain and Phokeer, Amreesh and Chung, Taejoong},
title = {RoVista: Measuring and Analyzing the Route Origin Validation (ROV) in RPKI},
year = {2023},
booktitle = {Proceedings of the 2023 ACM Internet Measurement Conference},
url = {https://doi.org/10.1145/3618257.3624806},
doi = {10.1145/3618257.3624806},
series = {IMC '23}
}

@misc{fcc2026nprm,
  author = {{Federal Communications Commission}},
  title  = {Protecting Against National Security Threats in Domestic Telecommunications Service, Notice of Proposed Rulemaking, FCC 26-29},
  year   = {2026},
  month  = may,
  url    = {https://docs.fcc.gov/public/attachments/FCC-26-29A1.pdf}
}

@misc{dmit2026,
  author = {{DMIT Inc.}},
  title  = {Comments of DMIT Inc.},
  year   = {2026},
  month  = jun,
  note   = {WC Docket No. 26-82, filed June 8, 2026},
  url    = {https://www.fcc.gov/ecfs/document/106070975514494/1
  }
}

@misc{beers2026,
  author = {Amy Beers},
  title  = {Public Comment, WC Docket No. 26-82},
  year   = {2026},
  month  = may,
  note   = {Filed May 8, 2026},
  url    = {https://www.fcc.gov/ecfs/document/105082088606396/1}
}

@misc{cccme2026,
  author = {{China Chamber of Commerce for Import and Export of Machinery and Electronic Products}},
  title  = {Comments on FCC's Proposed Rule: Protecting Against National Security Threats in Interstate Telecommunications Services},
  year   = {2026},
  month  = jun,
  note   = {WC Docket No. 26-82, filed June 5, 2026},
  url    = {https://www.fcc.gov/ecfs/document/10605184298289/1}
}

@misc{ustelecom,
  author = {{USTelecom -- The Broadband Association}},
  title  = {Comments of USTelecom -- The Broadband Association},
  year   = {2026},
  month  = jun,
  note   = {WC Docket No. 26-82, filed June 8, 2026},
  url    = {https://www.fcc.gov/ecfs/document/10608060236446/1}
}

@misc{tia2026,
  author = {{Telecommunications Industry Association}},
  title  = {Comments of the Telecommunications Industry Association},
  year   = {2026},
  month  = jun,
  note   = {WC Docket No. 26-82, filed June 8, 2026},
  url    = {https://www.fcc.gov/ecfs/document/1060896023279/1}
}

@misc{iti2026,
  author = {{Information Technology Industry Council}},
  title  = {Comments of the Information Technology Industry Council},
  year   = {2026},
  month  = jun,
  note   = {WC Docket No. 26-82, filed June 8, 2026},
  url    = {https://www.fcc.gov/ecfs/document/106081773002043/1}
}

@misc{chinaunicom2026,
  author = {{China Unicom (Americas) Operations Limited}},
  title  = {Comments of China Unicom (Americas) Operations Limited},
  year   = {2026},
  month  = jun,
  note   = {WC Docket No. 26-82, filed June 8, 2026},
  url    = {https://www.fcc.gov/ecfs/document/1060859276512/1}
}

@misc{von2026,
  author = {{Voice on the Net Coalition}},
  title  = {Comments of the Voice on the Net Coalition},
  year   = {2026},
  month  = jun,
  note   = {WC Docket No. 26-82, filed June 8, 2026},
  url    = {https://www.fcc.gov/ecfs/document/1060890275097/1}
}

@misc{ncta,
  author = {{NCTA -- The Internet \& Television Association}},
  title  = {Comments of NCTA -- The Internet \& Television Association},
  year   = {2026},
  month  = jun,
  note   = {WC Docket No. 26-82, filed June 8, 2026},
  url    = {https://www.fcc.gov/ecfs/document/1060846771064/1}
}

@misc{nydps2026,
  author = {{New York State Public Service Commission}},
  title  = {Comments of the New York State Public Service Commission},
  year   = {2026},
  month  = jun,
  note   = {WC Docket No. 26-82, filed June 8, 2026},
  url    = {https://www.fcc.gov/ecfs/document/10608589507289/1}
}

@misc{chinatelecom2026,
  author = {{China Telecom (Americas) Corporation}},
  title  = {Comments of China Telecom (Americas) Corporation},
  year   = {2026},
  month  = jun,
  note   = {WC Docket No. 26-82, filed June 8, 2026},
  url    = {https://www.fcc.gov/ecfs/document/10608082534596/1}
}

@misc{ntca,
  author = {{NTCA -- The Rural Broadband Association}},
  title  = {Comments of NTCA -- The Rural Broadband Association},
  year   = {2026},
  month  = jun,
  note   = {WC Docket No. 26-82, filed June 8, 2026},
  url    = {https://www.fcc.gov/ecfs/document/1060873258429/1}
}

@misc{incompas2026,
  author = {{INCOMPAS}},
  title  = {Comments of INCOMPAS},
  year   = {2026},
  month  = jun,
  note   = {WC Docket No. 26-82, filed June 8, 2026},
  url    = {https://www.fcc.gov/ecfs/document/10608583016287/1}
}

@misc{ctia2026comments,
  author = {{CTIA}},
  title  = {Comments of CTIA},
  year   = {2026},
  month  = jun,
  note   = {WC Docket No. 26-82, filed June 8, 2026},
  url    = {https://www.fcc.gov/ecfs/document/10608157971953/1}
}

@misc{chen2026,
  author = {Ben Chen},
  title  = {Comment, WC Docket No. 26-82},
  year   = {2026},
  month  = jun,
  note   = {Filed June 22, 2026},
  url    = {https://www.fcc.gov/ecfs/document/26109835185/1}
}

@misc{fdd,
  author = {{Foundation for Defense of Democracies}},
  title  = {Comments of the Foundation for Defense of Democracies},
  year   = {2026},
  month  = jul,
  note   = {WC Docket No. 26-82, filed July 6, 2026},
  url    = {https://www.fcc.gov/ecfs/document/26109974398/1}
}

@misc{msf2026,
  author = {Andrew Langer},
  title  = {Comments of the Main Street Foundation's Center for Regulatory Analysis and Engagement},
  year   = {2026},
  month  = jul,
  note   = {WC Docket No. 26-82, filed July 7, 2026},
  url    = {https://www.fcc.gov/ecfs/document/26109998299/1}
}

@misc{scarborough2026,
  author = {James E. Scarborough},
  title  = {Comment, WC Docket No. 26-82},
  year   = {2026},
  month  = jul,
  note   = {Express comment, filed July 8, 2026},
  url    = {https://www.fcc.gov/ecfs/filing/26110000284}
}

@misc{feith2026,
  author = {David Feith},
  title  = {Comment of David Feith, Hudson Institute},
  year   = {2026},
  month  = oct,
  note   = {WC Docket No. 26-82, filed October 6, 2026},
  url    = {https://www.fcc.gov/ecfs/document/26110079685/1}
}

\appendix
\section*{Ethics Considerations}

We followed established guidance for ethical Internet measurement, including the Menlo Report and the recommendations of Partridge and Allman. This work involves no human subjects and collects no personally identifiable information. 

\textbf{Traceroutes.} Before running any measurements, we contacted the RIPE NCC, described the purpose and method of our study, and explained why it needed additional credits; the RIPE NCC approved the credit allocation. We ran all traceroutes and pings on RIPE Atlas, within its terms of use and credit-based rate limits. Each traceroute was a one-off IPv4 ICMP Paris traceroute that sent two packets per hop and stopped after at most 32 hops. We used at most one source probe per ASN and at most 100 destinations per country, which spread the load across many networks so that no single network received more than a small number of packets.

\textbf{Experimental Route Exclusion using RPKI.} To make PCCW reject the treatment route, we used an RPKI ROA covering only our experimental prefix and served it only to PCCW's RPKI validators, without affecting routes to other destinations or disrupting traffic to any real users. This experiment cannot invalidate, or otherwise affect, any route for address spaces we do not control. We obtained approval from PEERING Testbed with the detailed experiment settings and follow their egress routing policy. We announced only the two /24 prefixes PEERING allocated to us: one treatment and one control, from PEERING’s AS47065. The RPKI publication server is controlled by us and only serves certificates for this experiment, thus no other servers will be impacted. The invalid ROA was served in 11 windows totaling about 32 hours between October 21 and October 25, 2026.

\textbf{Entity Mapping.} We name specific carriers and their affiliates because the proposed rule itself defines its scope by corporate identity, and every attribution we make comes from public records. However, these records may be incomplete or outdated, and definitive verification of ownership relationships would require information not publicly available. Some ASNs may therefore be incorrectly included or omitted. Given these uncertainties and the risk of over-compliance with a broadly defined rule, our lists of covered ASNs should not be used as blocklists. Our goal is to inform the public rulemaking through empirical measurements, not to advocate for or against any party.

\begin{table*}[!t]
\centering
\small
\begin{tabular}{lrrr}
\toprule
\textbf{Collector} & \textbf{Peer Sessions} &
\textbf{BGP Observations} & \textbf{Unique AS Links} \\
\midrule
\textbf{RouteViews (11)} & \textbf{522} & \textbf{191,197,416} & \textbf{317,627} \\
\quad route-views.linx    & 95  & 40,926,114 & 215,535 \\
\quad route-views.sg      & 105 & 28,384,571 & 203,995 \\
\quad route-views.eqix    & 82  & 27,828,953 & 191,787 \\
\quad route-views3        & 33  & 24,388,393 & 203,238 \\
\quad route-views.chicago & 59  & 19,105,866 & 182,950 \\
\quad route-views2        & 21  & 19,046,421 & 174,891 \\
\quad route-views.sydney  & 51  & 13,663,129 & 177,755 \\
\quad route-views.amsix   & 32  & 11,022,090 & 180,569 \\
\quad route-views.wide    & 10  & 3,954,590  & 148,040 \\
\quad route-views.bknix   & 28  & 1,990,956  & 137,566 \\
\quad route-views.phoix   & 6   & 886,333    & 80,695 \\
\midrule
\textbf{RIPE RIS (6)} & \textbf{332} & \textbf{98,117,343} & \textbf{279,041} \\
\quad rrc00 & 109 & 54,510,235 & 243,641 \\
\quad rrc19 & 66  & 11,618,099 & 174,688 \\
\quad rrc23 & 59  & 11,152,837 & 177,421 \\
\quad rrc11 & 45  & 10,114,392 & 174,917 \\
\quad rrc06 & 21  & 6,786,447  & 157,393 \\
\quad rrc26 & 32  & 3,935,333  & 162,804 \\
\midrule
\textbf{All 17} & \textbf{854} & \textbf{289,314,759} & \textbf{380,328} \\
\bottomrule
\end{tabular}
\caption{BGP Collector Coverage and Contributions.}
\label{tab:bgp-collectors}
\end{table*}

\section*{Generative AI}
Following the ACM policy on authorship and the IMC requirements, we
disclose every use of generative AI in this work. We used generative AI tools to assist with code generation. However, we specified the exact design of all measurements, analyses, and visualizations and meticulously reviewed all generated code. All numbers reported in the paper were produced by code that
the authors ran, and inspected ourselves.
We also used generative AI for editorial purposes, primarily to improve the grammar and clarity of the manuscript.

\end{document}